\documentclass{ieeeoj}

\usepackage{cite}
\usepackage{amsmath,amssymb,amsfonts}
\usepackage{fix-cm}
\usepackage{graphicx}
\usepackage{xcolor}
\usepackage{textcomp}
\usepackage{array}
\usepackage{xurl}
\usepackage{microtype}
\usepackage{booktabs}
\usepackage{pgfplots}
\pgfplotsset{compat=1.18}
\usetikzlibrary{arrows.meta,positioning}
\usepackage{hyperref}
\graphicspath{{figures/}}

\JournalAcronym{OAJPE}
\jname{IEEE Open Access Journal of Power and Energy}
\AtBeginDocument{\definecolor{green}{cmyk}{1,0,1,0.5}}
\def\OJlogo{\vspace{-14pt}\includegraphics[height=28pt]{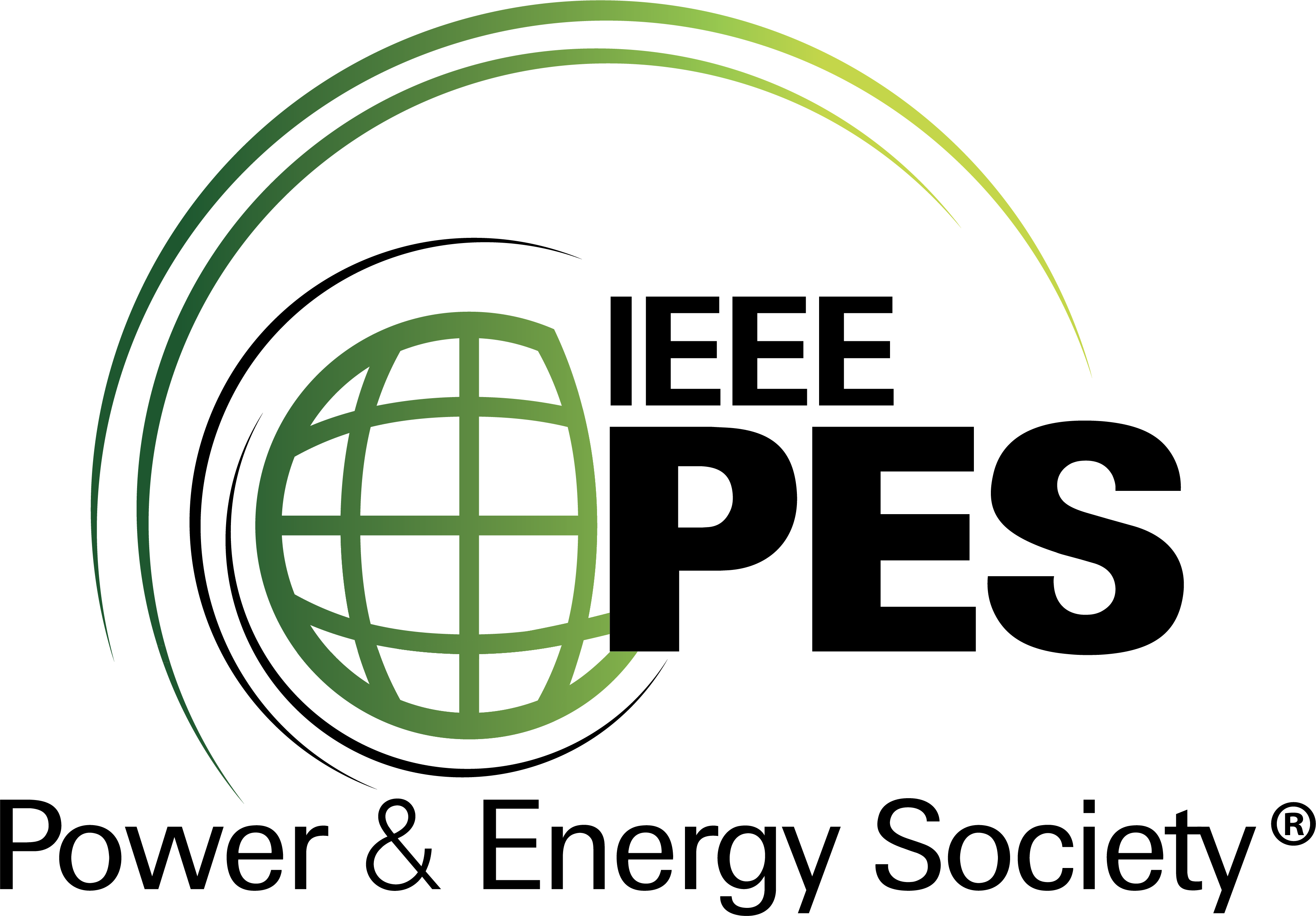}}

\makeatletter
\let\oajpe@figurecaptionfont\figcapfont
\renewcommand{\figcapfont}{\oajpe@figurecaptionfont
  \leftskip=0pt\rightskip=0pt\parfillskip=0pt plus1fil\relax}
\let\oajpe@tablecaptionfont\tablecapfont
\renewcommand{\tablecapfont}{\oajpe@tablecaptionfont
  \leftskip=0pt\rightskip=0pt\parfillskip=0pt plus1fil\relax}

\def\oajpe@submissionfooters{%
  \def\@evenfoot{\hbox to \textwidth{{\rffont\thepage}\hfill}}%
  \def\@oddfoot{\hbox to \textwidth{\hfill{\rffont\thepage}}}%
}
\def\oajpe@logohead#1{%
  \vbox to\headheight{\vss
    \hbox to\textwidth{#1\includegraphics[height=28pt]{figures/pes_logo.png}}%
    \kern4pt\hrule height.3pt}%
}
\def\ps@headings{%
  \def\@oddhead{\oajpe@logohead{\hfill}}%
  \def\@evenhead{\vbox to\headheight{\vss
    \hbox to\textwidth{\rfxfont\rightmark:\ \leftmark\hfill}%
    \kern4pt\hrule height.3pt}}%
  \oajpe@submissionfooters
}
\def\ps@plain{%
  \def\@oddhead{\vbox to\headheight{\vss
    \hbox to\textwidth{\includegraphics[height=28pt]{figures/pes_logo.png}\hfill}%
    \kern4pt\hrule height.3pt
    \ifnum\value{page}=1\relax
      \vbox to 0pt{\kern10pt\hsize=\textwidth\parindent=0pt
        \normalfont\sffamily\fontsize{8.75}{11}\selectfont
        This work has been submitted to the IEEE for possible publication.\par
        Copyright may be transferred without notice, after which this version may no longer be accessible.\par\vss}%
    \fi}}%
  \let\@evenhead\@oddhead
  \oajpe@submissionfooters
}
\makeatother
\begin{document}
\bstctlcite{author-names-control}

\title{Beyond Forecast Accuracy: Decision-Centric Evaluation of Chronos-2-Derived Probabilities for Day-Ahead Coincident-Peak Battery Planning}

\author{Daisuke Kodaira\affilmark{1}, Member, IEEE}
\affil{Institute of Systems and Information Engineering, University of Tsukuba,
Tsukuba, Ibaraki 305--8577, Japan}
\corresp{CORRESPONDING AUTHOR: Daisuke Kodaira
(e-mail: kodaira.daisuke.gf@u.tsukuba.ac.jp).}
\authornote{The research was supported by ENERES Co., Ltd. through a commissioned research project.}

\markboth{Forecast Information and Coincident-Peak Battery Planning}{Kodaira}

\begin{abstract}
Electricity retailers can reduce capacity-related costs by scheduling battery discharge during regional monthly demand peaks. Because peak timing is unknown in advance, demand forecasts are needed for battery planning. Time-series foundation models can provide forecasts without task-specific training, potentially reducing model development and maintenance burdens. However, the economic value of foundation models relative to task-specific models remains insufficiently evaluated under practical operating rules. This study compares the time-series foundation model Chronos-2 with XGBoost trained on the target data for day-ahead battery planning. Using Tokyo-area and retailer demand data, the study evaluates a threshold-based operating-day selection policy informed by discussions with a Japanese electricity retailer. Threshold-based selection is compared with daily scheduling under different battery throughput costs. Economic evaluation includes peak-reduction benefits, changes in electricity purchase costs, and battery throughput costs. Across six summer and winter test months, Chronos-2 achieved lower errors than XGBoost in both peak-update probability and peak-hour forecasts. Under the base-case cost assumptions, Chronos-2’s estimated net value was approximately 1.8\% higher than XGBoost’s with daily scheduling. With model-specific day-selection thresholds, however, Chronos-2’s estimated net value was approximately 28\% lower than XGBoost’s. Forecasting and control should therefore be evaluated jointly under the relevant operating rules and cost assumptions.
\end{abstract}

\begin{IEEEkeywords}
Battery energy storage, Chronos-2, coincident peak, decision-centric evaluation, probabilistic load forecasting, time-series foundation models.
\end{IEEEkeywords}

\maketitle

\section{Introduction}
\IEEEPARstart{C}{oincident} peak refers to a customer's or retailer's demand
during a peak interval of the wider electricity system. Charges tied to
demand at the system peak depend on when the system peaks, whereas charges
based on the participant's own maximum demand reward reducing the
participant's individual peak.
For example, Japan's fiscal year 2026 rules allocate capacity contributions
among established retailers using retailer demand during regional monthly
peak hours in the preceding fiscal year's summer and winter months,
adjusted for changes in contracted demand
\cite{occto2026capacity-manual}. In Ontario, Canada, Class A consumers'
shares of Global Adjustment costs depend on each consumer's demand contribution
during five provincial peak hours in a May--April base period, with the
allocation applied in the following July--June period
\cite{ieso2025ici}. The assessment periods, liable parties, and cost
components differ, but Japanese capacity contributions and Ontario Global
Adjustment both link cost responsibility to demand at system peaks.
Coincident-peak management therefore seeks to reduce cost exposure by
shifting consumption or discharging storage during system peak intervals,
rather than simply lowering a participant's own maximum
demand.

Day-ahead coincident-peak management couples peak prediction to limited
battery response. An Ontario 5CP study found that even state-of-the-art
prediction required ten or more curtailment days and could still miss a
top-five peak \cite{jiang2016ontario5cp}. For Duke Energy Progress, an
ensemble method captured 69 of 72 monthly peak days at a 3\%
exceedance-probability threshold and ranked the actual peak hour among the
two highest-probability hours on 90\% of peak days
\cite{fu2022peak-demand}. Using North Carolina utility data, Wu et al.
combined a peak-day-probability threshold with model predictive control
for battery dispatch \cite{wu2022design}. The peak-prediction and
battery-dispatch findings motivate joint
evaluation of peak probability, timing, and operating rules.

Using peak forecasts in routine battery planning also involves the effort
of developing and updating demand models. A time-series foundation model
is pretrained on diverse time series to learn patterns intended for reuse
across different series and forecasting tasks
\cite{ansari2024chronos,ansari2025chronos2}. Some time-series foundation models support
zero-shot forecasting: the user supplies the target demand history, and
the model generates predictions without updating pretrained weights
on the target demand series \cite{ansari2025chronos2}. For electricity retailers,
reusing a pretrained model without local weight updates may reduce the need to develop and
retrain dedicated demand models and the associated maintenance burden
\cite{obermeier2026fets}. The expected reductions in development,
retraining, and maintenance motivate
considering foundation models for retailer demand forecasting.
For example, Chronos-2 supports zero-shot forecasting and
can incorporate external variables, including calendar features used in
the present study \cite{ansari2025chronos2}.

Chronos-2's original evaluation reports competitive zero-shot accuracy on
general-purpose forecasting benchmarks, including fev-bench, which covers
tasks with and without external variables
\cite{ansari2025chronos2,shchur2025fev}. In energy forecasting, FETS reports
lower overall median normalized root-mean-square error for
covariate-informed Chronos-2 than for task-specific XGBoost
\cite{obermeier2026fets}. However, benchmark accuracy alone does not
establish operational value. Research on electricity-price arbitrage,
a different battery operating objective, illustrates that accuracy and
profit rankings need not coincide \cite{maciejowska2026statistical}.
In coincident-peak battery planning, forecasts guide both operating-day
selection and the allocation of discharge across hours. Average demand
error therefore needs to be complemented by evaluation of peak-related
decisions and discharge timing. Economic value also depends on the
day-selection policy and costs, motivating a comparison of threshold-based
and daily planning under common battery conditions.

We compare fixed-weight Chronos-2 with XGBoost trained on target demand
for day-ahead coincident-peak battery planning. Using TEPCO Tokyo-area
and ENERES retailer demand \cite{eneres-services}, we evaluate a research
policy for threshold-based day selection informed by information provided
by ENERES. The simulation and its results concern this research policy.
ENERES's current operating procedures and actual operating performance
are outside the scope of the evaluation. A Seasonal Naive forecast for
both demand series serves as a forecast-accuracy and base-cost operating
benchmark. Area forecast residuals yield peak-update probabilities and
conditional peak-hour distributions. Validation selects thresholds.
Update probability selects days and scales peak-response benefit, and
peak timing weights hourly response. We examine day selection and schedule
weighting separately before comparing daily and threshold-based planning.
Net value accounts for final monthly peak reduction, changes in
electricity purchases, and battery throughput costs.

The comparison addresses the following questions:
\begin{enumerate}
    \item Can a time-series foundation model with pretrained weights held
    fixed, rather than fine-tuned on the target demand series, improve
    peak-update probabilities and conditional peak-hour forecasts relative
    to a model trained on the target demand series?
    \item How does forecast accuracy translate into economic value when
    forecasts guide both the choice of operating days and the allocation
    of battery discharge?
    \item How do threshold-based day selection, daily planning, and battery
    throughput costs affect the economic ranking of forecasting models?
\end{enumerate}

The corresponding contributions are:
\providecommand{\StudyChronosThreshold}{0.480}
\providecommand{\StudyXGBThreshold}{0.340}
\providecommand{\StudyNaiveThreshold}{0.500}
\providecommand{\StudyTimingDays}{27}
\providecommand{\StudyXGBDepth}{6}
\providecommand{\StudyXGBLearningRate}{0.0300}
\providecommand{\StudyXGBRounds}{1500}
\begin{enumerate}
    \item \textbf{Evaluation of decision-relevant forecasts.} The evaluation compares
    peak-update probabilities and conditional peak-hour distributions on
    common evaluation dates. Over the six study months, Chronos-2 reduced update Brier loss by 8.28\% relative to XGBoost
    (Table~\ref{tab:forecast-performance}).
    \item \textbf{Connection between accuracy and economic value.} The analysis traces
    forecasts through operating-day selection and dispatch to net value,
    distinguishing complete configurations from controlled changes to one input.
    At a common preparation threshold, replacing only the day-selection
    probability supplied by XGBoost with Chronos-2 probability increased normalized net value by 19.3 percentage points, with the other forecasts fixed to Chronos-2
    (Fig.~\ref{fig:forecast-input-contrast}).
    \item \textbf{Joint assessment of models and operating rules.} Schedules are
    reoptimized across throughput costs to compare models under
    threshold-based day selection and daily planning. At the base cost, Chronos-2's normalized net value
    under daily planning was 2.81 percentage points higher than XGBoost's,
    reversing the Chronos-2 and XGBoost ranking under threshold-based day selection
    (Table~\ref{tab:policy-accounting} and Fig.~\ref{fig:cost-policy-value}).
\end{enumerate}

\section{Coincident-Peak Battery Planning Problem}
\label{sec:demand-cutoff}

\subsection{Retailers, Aggregators, and Capacity Costs}

In Japan, an electricity retailer forecasts customer demand, procures
energy through bilateral contracts, and buys shortfalls or sells surplus
energy in the Japan Electric Power Exchange (JEPX) day-ahead market.
The market trades the following day's electricity in 48 half-hour
products; subsequent intraday trading accommodates changes in procurement
needs \cite{jepx_spot_guide}. An aggregator coordinates distributed
batteries and controllable loads to provide flexibility to electricity
companies \cite{meti2022aggregator}. Retailing supplies customers, while
aggregation organizes resources that can change net electricity demand.
Aggregators can also offer qualifying resources in capacity markets,
which procure available supply, and balancing markets, which procure
adjustments to maintain the supply--demand balance
\cite{meti2023dr-markets}.
ENERES provides both retail and aggregation services
\cite{eneres-services}. The study examines the retail-supply application of battery
scheduling, which changes electricity purchases and coincident-peak demand.

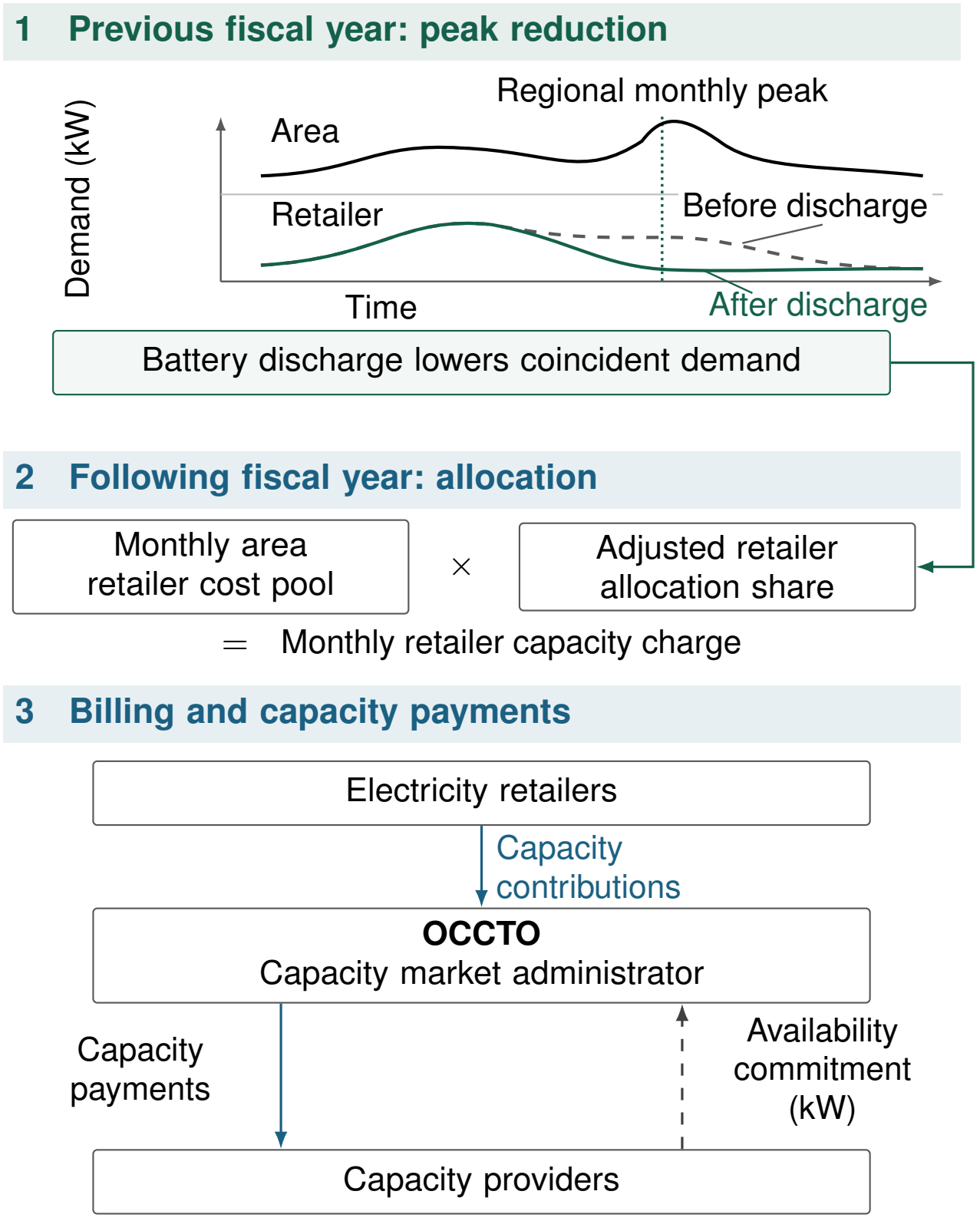
\begin{figure}[t]
\centering
\definecolor{capacitygreen}{HTML}{14604B}
\definecolor{capacityblue}{HTML}{1B6082}
\begin{tikzpicture}[
    x=\columnwidth,y=1cm,
    font=\sffamily\fontsize{8}{9.5}\selectfont,
    heading/.style={text width=.93\columnwidth,align=left,inner sep=3pt,
        font=\sffamily\bfseries\fontsize{8.5}{10}\selectfont},
    box/.style={draw=black!65,rounded corners=1pt,align=center,
        inner sep=3pt,minimum height=.55cm},
    arrow/.style={-{Latex[length=1.5mm]},line width=.6pt},
    curve/.style={line width=.8pt}]
\path[use as bounding box] (0,0) rectangle (1,-10.5);

\node[heading,fill=capacitygreen!10,text=capacitygreen] at (.5,-.25)
    {1\quad Previous fiscal year: peak reduction};
\node at (.68,-.78) {Regional monthly peak};
\draw[-{Latex[length=1.2mm]},black!65,line width=.45pt]
    (.24,-2.4)--(.24,-.98);
\draw[-{Latex[length=1.2mm]},black!65,line width=.45pt]
    (.24,-2.4)--(.96,-2.4);
\node[rotate=90] at (.10,-1.69) {Demand (kW)};
\node at (.40,-2.62) {Time};
\draw[densely dotted,capacitygreen,line width=.65pt]
    (.68,-.98)--(.68,-2.4);
\node[anchor=west,fill=white,inner sep=1pt] at (.285,-1.10) {Area};
\node[anchor=west,fill=white,inner sep=1pt] at (.285,-1.82) {Retailer};
\draw[black!25] (.24,-1.65)--(.96,-1.65);
\draw[curve] (.28,-1.49) .. controls (.38,-1.46) and (.39,-1.2) .. (.48,-1.25)
    .. controls (.57,-1.28) and (.6,-1.53) .. (.66,-1.19)
    .. controls (.68,-.96) and (.7,-.96) .. (.74,-1.21)
    .. controls (.78,-1.45) and (.85,-1.4) .. (.94,-1.49);
\draw[curve,dashed,black!65] (.28,-2.26)
    .. controls (.4,-2.2) and (.42,-1.83) .. (.51,-1.91)
    .. controls (.59,-2.04) and (.62,-2.02) .. (.69,-2.02)
    .. controls (.77,-2.03) and (.8,-2.29) .. (.94,-2.29);
\draw[curve,solid,capacitygreen] (.28,-2.26)
    .. controls (.4,-2.2) and (.42,-1.83) .. (.51,-1.91)
    .. controls (.59,-2.04) and (.62,-2.28) .. (.69,-2.3)
    .. controls (.76,-2.32) and (.8,-2.29) .. (.94,-2.29);
\node[anchor=east,fill=white,inner sep=1pt] at (.95,-1.77)
    {Before discharge};
\draw[black!65,line width=.45pt] (.84,-1.91)--(.76,-2.07);
\node[anchor=east,text=capacitygreen,fill=white,inner sep=1pt] at (.95,-2.62)
    {After discharge};
\draw[capacitygreen,line width=.45pt] (.77,-2.50)--(.72,-2.30);
\node[box,draw=capacitygreen,text width=.81\columnwidth,
    fill=capacitygreen!5] (reduction) at (.49,-3.10)
    {Battery discharge lowers coincident demand};
\node[heading,fill=capacityblue!10,text=capacityblue] at (.5,-4.11)
    {2\quad Following fiscal year: allocation};
\node[box,text width=.37\columnwidth] at (.23,-4.86)
    {Monthly area\\retailer cost pool};
\node at (.48,-4.86) {$\times$};
\node[box,text width=.37\columnwidth] (share) at (.735,-4.86)
    {Adjusted retailer\\allocation share};
\draw[arrow,capacitygreen] (reduction.east)--(.99,-3.10)
    --(.99,-4.86)--(share.east);
\node[align=center] at (.5,-5.53)
    {$=$\quad Monthly retailer capacity charge};

\node[heading,fill=capacityblue!10,text=capacityblue] at (.5,-6.13)
    {3\quad Billing and capacity payments};
\node[box,text width=.75\columnwidth] (retailers) at (.5,-6.81)
    {Electricity retailers};
\node[box,text width=.75\columnwidth] (occto) at (.5,-8.21)
    {\textbf{OCCTO}\\Capacity market administrator};
\node[box,text width=.75\columnwidth] (providers) at (.5,-10.16)
    {Capacity providers};
\draw[arrow,capacityblue] (retailers.south)--
    node[right,align=left] {Capacity\\contributions} (occto.north);
\draw[arrow,capacityblue] ([xshift=-.2\columnwidth]occto.south)
    --([xshift=-.2\columnwidth]providers.north);
\node[align=center] at (.16,-9.21) {Capacity\\payments};
\draw[arrow,dashed,black!75] ([xshift=.2\columnwidth]providers.north)
    --([xshift=.2\columnwidth]occto.south);
\node[align=center] at (.84,-9.21) {Availability\\commitment\\(kW)};
\end{tikzpicture}
\caption{Capacity-cost allocation and the incentive for coincident-peak
battery operation in Japan. Dashed retailer traces show demand before
discharge; solid retailer traces show demand after discharge. Demand profiles
are schematic and not to scale.}
\label{fig:capacity-cost-allocation}
\end{figure}

Fig.~\ref{fig:capacity-cost-allocation} explains the capacity-cost incentive.
The Organization for Cross-regional Coordination of Transmission Operators,
Japan (OCCTO) collects capacity contributions from retailers and other
liable entities and pays capacity providers for securing supply. A
retailer's monthly bill, under the rule for established retailers, is the
area's retailer cost pool multiplied by
the retailer's adjusted allocation share. The allocation share uses retailer demand at
the previous fiscal year's regional monthly peak hours, with adjustments
for changes in contracted demand. July--September observations inform
April--September charges in the following fiscal year; December--February
observations inform October--March charges
\cite{occto2026capacity-manual}.
The six months evaluated here, in fiscal year 2025, are thus reference
months for fiscal year 2026 capacity contributions.

Discharging at regional monthly peak hours can therefore lower subsequent
capacity contributions, while charging and discharging also change energy
purchase costs. The relevant target is the regional peak hour, which may
differ from the retailer's own highest-demand hour. Battery planning
therefore requires choosing operating days and discharge hours before the
month's final regional peak is known.

\subsection{Simulation Workflow for Day-Ahead Battery Planning}
\label{sec:retailer-workflow}

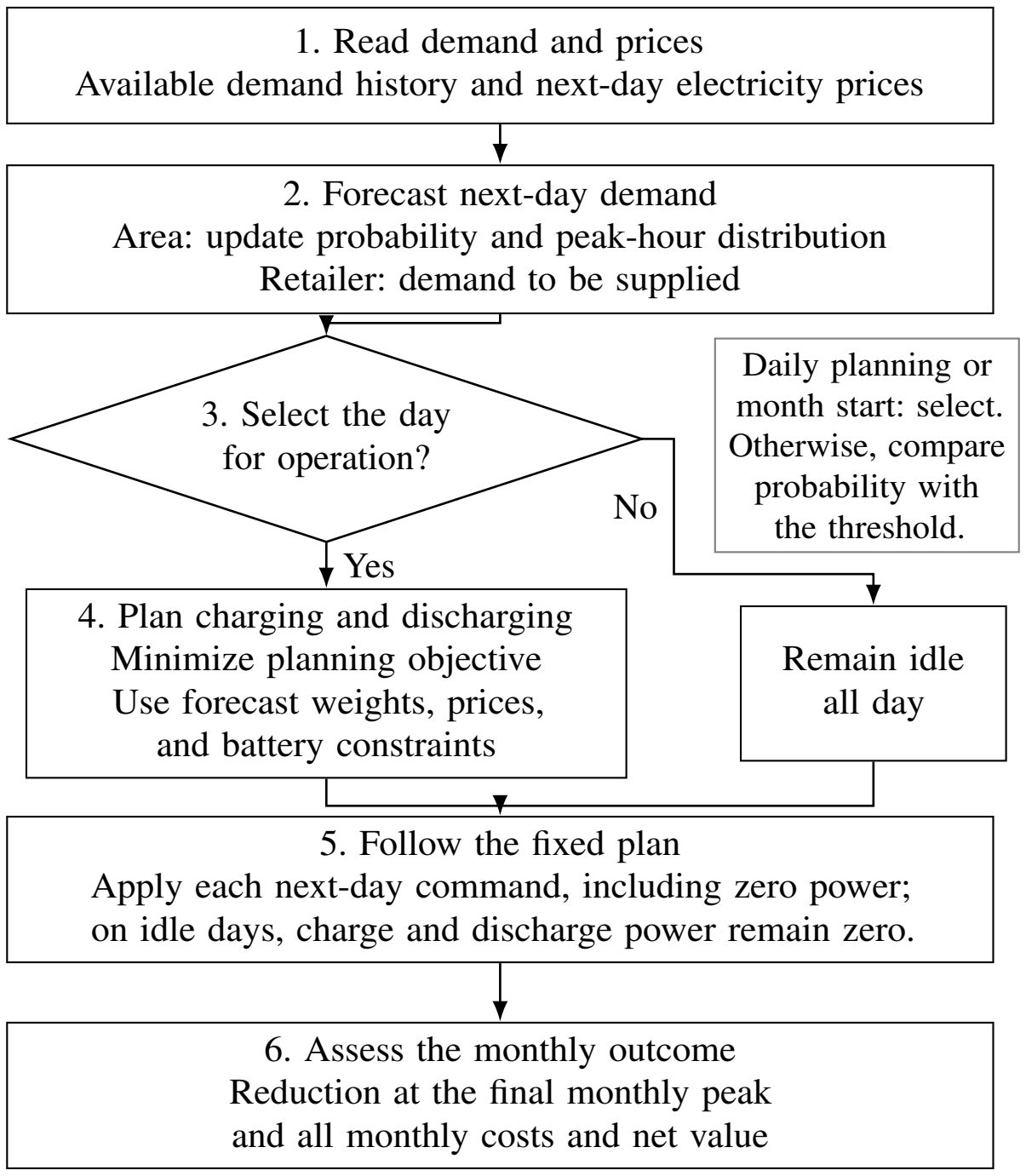
\begin{figure}[t]
\centering
\begin{tikzpicture}[
    x=1cm,y=1cm,
    stage/.style={draw=black,align=center,inner sep=3pt,
        font=\fontsize{8}{9.5}\selectfont},
    arrow/.style={-{Latex[length=1.6mm]},line width=.5pt},
    edge/.style={line width=.5pt}]
\node[stage,text width=7.45cm,minimum height=.9cm] (observe) at (4,9.8)
    {1. Read demand and prices\\
     Available demand history and next-day electricity prices};
\node[stage,text width=7.45cm,minimum height=1.15cm] (forecast) at (4,8.45)
    {2. Forecast next-day demand\\
     Area: update probability and peak-hour distribution\\
     Retailer: demand to be supplied};
\draw[arrow] (observe.south)--(forecast.north);
\draw[edge] (.2,6.9)--(2.65,7.7)--(5.1,6.9)--(2.65,6.1)--cycle;
\node[align=center,font=\fontsize{8}{9.5}\selectfont] at (2.65,6.9)
    {3. Select the day\\for operation?};
\draw[arrow] (forecast.south)--(4,7.8)--(2.65,7.8)--(2.65,7.7);
\node[stage,draw=black!50,text width=2.15cm,
    font=\fontsize{7.5}{9}\selectfont] at (6.85,6.85)
    {Daily planning or\\month start: select.\\
     Otherwise, compare\\probability with\\the threshold.};
\node[stage,text width=4.45cm,minimum height=1.2cm] (plan) at (2.65,5)
    {4. Plan charging and discharging\\
     Minimize planning objective\\
     Use forecast weights, prices,\\and battery constraints};
\node[stage,text width=1.85cm,minimum height=1.2cm] (idle) at (6.9,5)
    {Remain idle\\all day};
\draw[arrow] (2.65,6.1)--node[right,font=\fontsize{8}{9.5}\selectfont]{Yes}(plan.north);
\draw[arrow] (5.1,6.9)--(5.35,6.9)--
    node[left,font=\fontsize{8}{9.5}\selectfont]{No}(5.35,5.85)--
    (6.9,5.85)--(idle.north);
\node[stage,text width=7.45cm,minimum height=1.05cm] (execute) at (4,3.4)
    {5. Follow the fixed plan\\
     Apply each next-day command, including zero power;\\
     on idle days, charge and discharge power remain zero.};
\draw[edge] (plan.south)--(2.65,4.05)--(6.9,4.05)--(idle.south);
\draw[arrow] (4,4.05)--(execute.north);
\node[stage,text width=7.45cm,minimum height=1.05cm] (evaluate) at (4,1.8)
    {6. Assess the monthly outcome\\
     Reduction at the final monthly peak\\
     and all monthly costs and net value};
\draw[arrow] (execute.south)--(evaluate.north);
\end{tikzpicture}
\caption{Six-stage workflow used in the study simulation. Steps 1--4 precede operation.
Step 4 minimizes \eqref{eq:dispatch-objective}
subject to \eqref{eq:battery-constraints}. Step 5 simulates execution of the
fixed plan, and step 6 calculates monthly net value using \eqref{eq:value}.}
\label{fig:fixed-plan-workflow}
\end{figure}

Fig.~\ref{fig:fixed-plan-workflow} shows the simulation's six stages
in the order described below.

\noindent\textbf{1. Read demand and prices:}
Inputs are available area and retailer demand histories and next-day
electricity prices
(Section~\ref{sec:case-study-setup}-\ref{sec:forecast-settings}).

\noindent\textbf{2. Forecast next-day demand:}
Area forecasts provide update probability and conditional peak timing;
retailer forecasts provide demand for planning.
For dates other than month starts, the update event is
\begin{equation}
 Y_{d+1}=\mathbb{1}[P_{d+1}>M_d^{\mathrm{EOD}}],
 \label{eq:peak-update}
\end{equation}
where $d$ is the decision day, $P_{d+1}$ is the next day's maximum hourly
area demand in kW, $M_d^{\mathrm{EOD}}$ is the month's maximum hourly area
demand in kW through the end of $d$, and $Y_{d+1}$ is the update indicator.
The indicator function $\mathbb{1}[\cdot]$ equals one for a peak update
and zero otherwise.
Unobserved decision-day demand is forecast jointly with the next day to
estimate the month-to-date maximum.

\noindent\textbf{3. Select the day for operation:}
Update probability selects preparation days by \eqref{eq:activation}; daily
planning selects every day. Month starts are automatically selected and
excluded from probability scoring.

\noindent\textbf{4. Plan charging and discharging:}
Preparation minimizes \eqref{eq:dispatch-objective}
with forecast weights \eqref{eq:weight-sum} and battery constraints
\eqref{eq:battery-constraints}; selected days can have idle optima.

\noindent\textbf{5. Follow the fixed plan:}
Next-day commands remain fixed; unselected days use zero power.

\noindent\textbf{6. Assess the monthly outcome:}
Net value \eqref{eq:value} combines final regional monthly peak reduction
at a common coefficient with all electricity and throughput costs.
Superseded updates remain scored and incur operating costs but earn no
peak-reduction benefit.

\section{Proposed Forecast-to-Operation Framework}
\label{sec:forecast-operation-framework}

The proposed framework combines existing forecasting models with the
threshold-based day-selection policy evaluated in this study.
Subsection~\ref{sec:method-forecasting} covers forecasts and probabilities
(step~2); \ref{sec:method-planning} day selection and
scheduling (steps~3 and~4); and \ref{sec:method-realized-value}
fixed-plan execution and monthly assessment (steps~5 and~6).
Step~1 inputs and availability appear in
Sections~\ref{sec:demand-cutoff}-\ref{sec:retailer-workflow}
and~\ref{sec:case-study-setup}-\ref{sec:forecast-settings}.

\subsection{Forecasts and Locally Derived Probabilities}
\label{sec:method-forecasting}

\noindent\textbf{2. Forecast next-day demand:}
All models forecast 32 hours from 16:00 on $d$ through 23:00 on $d+1$
from the same 28-day hourly history (672 observations). Accuracy reporting
uses the 31 hours from 17:00; event construction uses all 32 hours.
Chronos-2 supplies median forecasts with fixed pretrained weights
\cite{ansari2025chronos2,amazon_chronos2_revision}. XGBoost uses median
regression, demand lags and summaries, and position within the forecast horizon
\cite{chen2016xgboost}. Chronos-2 and XGBoost use 12 known calendar features:
sine and cosine pairs for time of day and
annual phase, seven weekday indicators, and a Japanese holiday indicator
from jpholiday; annual phase accounts for leap years.
For each predicted hour, XGBoost uses 691 features: 672 demand lags,
the mean and maximum over the preceding 1, 7, and 28 days, the 12 calendar
variables, and position within the forecast horizon. XGBoost predicts each horizon directly without
feeding predictions back as demand inputs.
XGBoost is tuned on 2023 forecasts and refitted monthly on up to 24 preceding
months, cut off at the forecast issue month's start.
Seasonal Naive repeats the latest available same-hour demand.

Issued forecasts and subsequently available observations provide complete
32-hour residual paths. A rolling library uses common successful origins
from the preceding 365 days, requiring at least 60 paths and excluding
tuning errors. Each equally weighted path is added to the current median,
with scenario demand clipped at zero, preserving observed dependence
across hours. The first eight scenario hours update the known monthly
maximum; the next 24 determine the update event in \eqref{eq:peak-update}.

Smoothed update probability and conditional timing are
\begin{equation}
 \widehat p=\frac{K+1}{N+2},\qquad
 \pi_h=\frac{\nu_h+1/24}{K+1},\quad \sum_{h=0}^{23}\pi_h=1,
 \label{eq:event-probability}
\end{equation}
where $\widehat p$ is the update probability, $\pi_h$ is the conditional
probability of peak hour $h=0,\ldots,23$, $N$ is the number of residual
paths, $K$ counts paths with a peak update, and $\nu_h$ counts peak-hour
votes from update paths, splitting ties equally.
Section~\ref{sec:case-study-setup}-\ref{sec:forecast-settings} specifies the
model settings; the implementation is retained
with the study code \cite{area_peak_current_code}.

\subsection{Day Selection and Probability-Weighted Planning}
\label{sec:method-planning}

\noindent\textbf{3. Select the day for operation:}
Day selection determines whether a battery schedule is computed:
\begin{equation}
 u=\mathbb{1}[\widehat p^{\mathrm{gate}}\ge\theta],
 \label{eq:activation}
\end{equation}
where $u$ is the preparation indicator, $\theta$ is the probability
threshold, and $\widehat p^{\mathrm{gate}}$ is the day-selection update
probability. Validation selects the threshold, fixed during evaluation.
Daily planning sets $u=1$ for every operating day;
month-start preparation also sets $u=1$. The month-start update probability
remains undefined.

\noindent\textbf{4. Plan charging and discharging:}
On a selected day, planning weights determine the importance assigned to
peak response:
\begin{equation}
 w_{Jh+j}=\widehat p^{\mathrm{weight}}\pi_h^{\mathrm{timing}}/J,
 \quad j=1,\ldots,J,
 \label{eq:weight-sum}
\end{equation}
where $J$ is the positive integer number of equal-length planning
intervals within each forecast timing interval, $h$ indexes the next day's
forecast timing intervals from zero,
$j=1,\ldots,J$ indexes subdivisions, and $w_t$ weights planning interval
$t$. Planning uses update probability $\widehat p^{\mathrm{weight}}$ and
conditional timing $\pi_h^{\mathrm{timing}}$, potentially from different
models than day selection. Equal division preserves probability mass:
$\sum_t w_t=\widehat p^{\mathrm{weight}}$.
In the present case study, $J=2$, so each hourly probability is divided
equally between two half-hour planning intervals.
Daily planning retains forecast-based weights. Month starts use effective
planning probability one and an unconditional peak-time distribution
formed from all residual scenarios.

Each prepared day minimizes
\begin{equation}
 \begin{aligned}
 \min_{\{c_t,g_t,E_t,b_t\}}\quad
 &\lambda\sum_{t=1}^{T} w_t(\widehat L_t+c_t-g_t)\\
 &+\gamma\Delta\sum_{t=1}^{T}(c_t+g_t)\\
 &+\Delta\sum_{t=1}^{T}a_t(\widehat L_t+c_t-g_t),
 \end{aligned}
 \label{eq:dispatch-objective}
\end{equation}
where $\widehat L_t$ is forecast retailer demand in kW, $c_t$ and $g_t$ are
charging and discharging powers in kW, and $\Delta$ is planning interval
length in hours. The next day contains $T$ intervals; $E_t$ is end-of-interval
stored energy in kWh and $b_t$ is binary, permitting charging when one.
The coefficient $\lambda$ is the
peak-reduction coefficient in JPY/kW, $\gamma$ is the throughput cost in
JPY/kWh, and $a_t$ is the electricity price in JPY/kWh.
The JPY objective's first term penalizes forecast-weighted retailer demand
as a peak-exposure proxy. The second charges total charging and discharging
energy; the third values forecast electricity purchases after battery use.
The daily update-based objective is not the exact expected monthly net value;
step 6 assesses realized monthly net value separately.

Battery constraints are
\begin{equation}
 \begin{aligned}
 0&\le c_t\le P^{\mathrm c}b_t,\\
 0&\le g_t\le P^{\mathrm g}(1-b_t),\quad b_t\in\{0,1\},\\
 E_t&=E_{t-1}+\Delta\left(\eta^{\mathrm c}c_t
                         -\frac{g_t}{\eta^{\mathrm g}}\right),\\
 E^{\min}&\le E_t\le E^{\max},\\
 E_0&=E^{\mathrm{initial}},\quad E_T=E^{\mathrm{terminal}},
 \end{aligned}
 \label{eq:battery-constraints}
\end{equation}
where $P^{\mathrm c}$ and $P^{\mathrm g}$ are rated charging and discharging
powers in kW, $\eta^{\mathrm c}$ and $\eta^{\mathrm g}$ are dimensionless
charging and discharging efficiencies. Stored-energy quantities in kWh are
the bounds $E^{\min}$ and $E^{\max}$, initial energy $E^{\mathrm{initial}}$,
and required terminal energy $E^{\mathrm{terminal}}$.
Power limits and transitions apply for $t=1,\ldots,T$; energy bounds cover
$t=0,\ldots,T$, including initial and terminal states.
The binary variable prevents simultaneous charging and discharging.

The linear objective, linear constraints, and binary variables form a
mixed-integer linear program. HiGHS uses branch-and-cut \cite{highs_solver}:
continuous relaxations provide lower bounds, branching separates binary
choices, and cutting planes tighten relaxations. A selected day's plan
requires solver-certified optimality within numerical tolerances and
successful battery feasibility checks. An unselected day skips optimization
and uses zero commands; a selected day's optimum can also be idle.
Weights can change scheduling without changing day selection.
Section~\ref{sec:case-study-setup}-\ref{sec:operating-settings} gives the
case-specific constraints and solver settings.

\subsection{Realized Value}
\label{sec:method-realized-value}

\noindent\textbf{5. Follow the fixed plan:}
Next-day charging and discharging commands are fixed before operation and
applied unchanged to historical demand. Unselected days use zero power.

\noindent\textbf{6. Assess the monthly outcome:}
The earliest hour of maximum pre-operation area demand defines each
monthly peak. Reduction $\Delta L_{r,m}$ in kW
averages $g_t-c_t$ over the peak hour's two intervals; $r$ indexes
forecasting and operating configurations and $m$ months. Monthly
accounting uses
\begin{align}
 Q_{r,m}&=\Delta\sum_t(c_t+g_t),
 \label{eq:monthly-throughput}\\
 C^{\mathrm{energy}}_{r,m}&=\Delta\sum_t a_t(c_t-g_t),
 \label{eq:monthly-energy-cost}
\end{align}
where $Q_{r,m}$ is throughput (kWh) and $C^{\mathrm{energy}}_{r,m}$
purchase-cost change (JPY); both sums include every operating interval.
Net value and normalization are
\begin{align}
 V_{r,m}&=\lambda_m\Delta L_{r,m}-\gamma Q_{r,m}
                  -C^{\mathrm{energy}}_{r,m},
 \label{eq:value}\\
 U_r&=100\frac{\sum_m V_{r,m}}
                  {\sum_m\lambda_mP_m^{\mathrm{rated}}},
 \label{eq:normalized-value}
\end{align}
where $V_{r,m}$ is monthly net value (JPY), $U_r$ normalized total net value
(percent), $\lambda_m$ the monthly peak-reduction coefficient (JPY/kW),
and $P_m^{\mathrm{rated}}$ rated discharge power (kW).
The denominator values rated discharge at every evaluated monthly peak.
Purchase savings, including outside peak hours, enter as negative
electricity cost; $U_r$ can exceed 100\%. Differences are percentage
points (pp).

\section{Case Study Setup}
\label{sec:case-study-setup}

The case study covers data and forecast settings
(\ref{sec:forecast-settings}), operating settings
(\ref{sec:operating-settings}), evaluation tasks
(\ref{sec:evaluation-tasks}), and accounting and study boundaries
(\ref{sec:accounting-boundaries}).

\begin{table}[t]
\caption{Case-study conditions}
\label{tab:study-assumptions}
\centering
\footnotesize
\setlength{\tabcolsep}{3pt}
\begin{tabular}{@{}p{.29\columnwidth}p{.65\columnwidth}@{}}
\toprule
Item & Setting \\
\midrule
Evaluation & Jul.--Sep. and Dec. 2025; Jan.--Feb. 2026 \\
Demand sources & TEPCO area; ENERES retailer \\
Time intervals & Hourly area forecasts; half-hour battery commands and accounting \\
Decision and delay & Previous day 17:00; demand available 60 min after interval end \\
History & 28 days for all demand forecasts \\
Scoring and operation & 176 update-score days; 27 timing-score days; 182 operating days, including 6 month starts \\
Retailer forecast & Chronos-2; Seasonal Naive for the paired baseline \\
Software versions & chronos-forecasting 2.3.1; PyTorch 2.13.0+cpu; XGBoost 3.3.0; jpholiday 1.0.3; SciPy 1.18.0 \\
Battery & 1.20 MWh; 500 kW in each direction; efficiency 0.950 each way \\
SOC & 10.0--90.0\%; initial 50.0\%; daily cyclic terminal condition \\
Base coefficients & $\lambda=586.6$ JPY/kW; $\gamma=0.0100$ JPY/kWh \\
Throughput costs & $\gamma\in\{0,0.01,0.1,1,5,10,20,50\}$ JPY/kWh \\
Fixed thresholds & Chronos-2: 0.480; XGBoost: 0.340; Seasonal Naive: 0.500 \\
Electricity prices & JEPX Tokyo, included; next-day prices assumed available at the previous day's 17:00 cutoff \\
\bottomrule
\end{tabular}
\end{table}

\subsection{Data and Forecast Settings}
\label{sec:forecast-settings}

TEPCO hourly Tokyo demand supplies forecast targets \cite{tepco_hourly_demand}.
The simulation uses separate half-hour Tokyo demand \cite{tepco_tokyo_demand},
averaged over complete clock-hour pairs for regional peak assessment, and
half-hour ENERES retailer demand.
The hourly forecast-target and operational series differ in demand values
but agree in update labels and monthly peak times for the study months.
The simulation fixes forecasts and plans at 17:00 on the preceding day. The assumed
60-min delay after interval ends limits observations to the 15:00--16:00
area average and 15:30--16:00 retailer average. All 48 next-day JEPX Tokyo
prices are assumed available by 17:00 \cite{jepx_spot_guide}; historical
publication times were not recorded. Planning and evaluation share prices.
Table~\ref{tab:study-assumptions} lists common conditions. Validation covers
April 2024--March 2025; January--March 2024 forecasts initialize the residual
library after XGBoost tuning at the end of 2023. Evaluation covers
July--September 2025 and December 2025--February 2026: 182 operating days
including six automatic month starts.

Chronos-2 keeps pretrained weights fixed, using chronos-forecasting and a
local SHA-256-verified checkpoint \cite{amazon_chronos2_revision}.
PyTorch inference processes one forecast task at a time with 32-bit
floating-point tensors and six CPU threads.
Separate forecasts for each demand series and issue time combine available history
with calendar inputs defined consistently across historical and forecast
intervals: time of day, weekday, holidays, and annual phase.
Area forecasts give 32 hourly medians (0.5 quantile) from 672 hourly observations.
Chronos-2 and XGBoost area comparisons share the \mbox{Chronos-2} retailer
forecast, which uses 28 days of half-hour demand (1,344 observations) and
calendar inputs to predict 64 half-hour intervals from 16:00, retaining
the next day's 48 medians.

XGBoost fits histogram-based gradient-boosted trees with quantile loss
\begin{equation}
 \rho_\tau(e)=e\bigl(\tau-\mathbb{1}[e<0]\bigr),
 \label{eq:quantile-loss}
\end{equation}
where $\rho_\tau(e)$ is the loss in kW, $e$ is observed demand minus forecast
demand in kW, $\tau\in(0,1)$ is the quantile level, and $\mathbb{1}[e<0]$
equals one for a negative error and zero otherwise. The case study uses
$\tau=0.5$, giving $\rho_{0.5}(e)=|e|/2$.
Underprediction and overprediction receive equal per-unit penalties, and
training targets the conditional median of demand given the forecast inputs.
The 18 tuning candidates combine maximum depths of 3, 6, or 9 with
learning rates of 0.03 or 0.10 and 300, 800, or 1,500 boosting rounds.
Selection minimizes mean daily absolute error over the 31 reported hours
for eligible 2023 target-day forecasts.
Ties favor shallower trees, fewer boosting rounds, and then a lower learning
rate. The selected configuration uses maximum depth \StudyXGBDepth{}, learning rate \StudyXGBLearningRate{},
and \StudyXGBRounds{} rounds. Hyperparameters remain fixed for validation
and evaluation; the model is refitted monthly.

All candidates use row and per-tree feature subsampling fractions of 0.8,
$L_2$ regularization coefficient 1, $L_1$ coefficient 0, random seed
20260908, and six CPU threads. For equally weighted training samples, each
child node requires at least one sampled example. Features use 32-bit
floating-point storage without standardization; early stopping is disabled.
Each monthly fit requires at least 12 months and 365 eligible forecast origins,
covering summer and winter; only observations available at the fitting cutoff
enter training.

\subsection{Operating Settings}
\label{sec:operating-settings}

Hourly peak-time forecasts map to 48 next-day half-hour planning intervals,
with $J=2$ and $\Delta=0.5$ h. Preparation threshold $\theta$ minimizes
false preparations plus missed updates on a 0.01 grid over the six summer
and winter validation months in April 2024--March 2025, excluding month
starts, with a March 31, 2025, 17:00 selection cutoff. Ties prefer fewer misses, fewer
false preparations, then a higher threshold. Selected thresholds are
\StudyChronosThreshold{} for Chronos-2, \StudyXGBThreshold{} for XGBoost,
and \StudyNaiveThreshold{} for Seasonal Naive. Selection targets daily
classification accuracy; monthly net value is evaluated separately.
Thresholds remain fixed during evaluation and cost experiments.

Month starts are prepared automatically with effective update probability
one for planning and undefined event probability. Timing uses
$(\nu_h^{\mathrm{all}}+1/24)/(N+1)$, where $N$ is the number of residual
scenarios and $\nu_h^{\mathrm{all}}$ counts peak-hour votes from all $N$
scenarios, with ties split equally. The case study imposes
$E^{\mathrm{terminal}}=E^{\mathrm{initial}}$ and
$\widehat L_t+c_t-g_t\ge0$: daily terminal energy equals initial energy,
and every interval prohibits export under forecast retailer demand.

SciPy supplies the HiGHS solver \cite{scipy_milp,highs_solver}.
Default optimality-gap tolerances are $10^{-4}$ relative and $10^{-6}$ JPY absolute,
with no time limit. Demand-only constants in \eqref{eq:dispatch-objective}
are subtracted before solving. Gap tolerances apply to the remaining
variable-dependent planning objective, without a monthly realized-value
error guarantee.

\subsection{Evaluation Tasks}
\label{sec:evaluation-tasks}

Forecast performance is measured by mean update and conditional timing Brier losses
\cite{brier1950verification,gneiting2007scoring}:
\begin{align}
 \ell_D^{\mathrm{update}}&=(\widehat p_D-Y_D)^2,\\
 \ell_D^{\mathrm{timing}}&=\sum_{h=0}^{23}(\pi_{D,h}-z_{D,h})^2,
 \label{eq:proper-losses}
\end{align}
where $D$ indexes scored days, $\ell_D^{\mathrm{update}}$ and
$\ell_D^{\mathrm{timing}}$ are dimensionless daily update and timing losses,
$\widehat p_D$ and $Y_D$ are the predicted update probability and observed
update indicator, and $\pi_{D,h}$ is the conditional probability for hour
$h=0,\ldots,23$. The observed target $z_{D,h}$ splits unit mass equally
among tied peak hours on an update day and is zero at other hours.
All models share 176 update-scoring days and \StudyTimingDays{} realized update days for
timing. Timing errors are summed over hours before averaging over days;
preparation decisions do not select scored dates.

The 182-day operating calendar includes the six first days of months,
when preparation is automatic. The remaining 176 days ask whether demand
will exceed the previous monthly maximum, including both positive and
negative outcomes. The \StudyTimingDays{} observed update days are the subset on which
the conditional peak-hour forecast can be scored. Peak-reduction benefit
instead uses the six final monthly peaks. Pooled forecast scores weight
each monthly result by the number of scored days in the month, so a
month with one update day contributes less timing evidence than a month
with several.

The economic comparison crosses the probability model with the timing model, giving four
configurations that use Chronos-2 or XGBoost for each input. Day selection
and planning weights share a probability model, with a model-specific
preparation threshold. Three additional contrasts replace XGBoost with
Chronos-2 for only preparation probability, planning-weight probability,
or timing, holding other inputs at Chronos-2 and the threshold at \StudyChronosThreshold{}.
The retailer forecast remains Chronos-2 throughout the model and input
comparisons. The one-input contrasts are not additive shares of the
complete-model comparison.

At the base cost, an additional baseline uses Seasonal Naive for both
area and retailer demand, under selected-days and every-day planning
(Table~\ref{tab:policy-accounting}). The baseline reuses the saved area probabilities,
timing distributions, and validation threshold of \StudyNaiveThreshold{}. Retailer forecasts
use the same 28-day available history, repeating the latest 48 available
half-hour observations over the 64-half-hour forecast horizon and retaining
the next day's 48 values. The issue time and release delay match the
Chronos-2 retailer forecast. The battery, prices, operating dates, and accounting
are shared. The Seasonal Naive comparison changes the complete forecasting
procedure; the one-input contrasts use a common Chronos-2 retailer forecast.

The cost comparison combines Chronos-2 and XGBoost with threshold-based or daily planning. At all eight
throughput costs in Table~\ref{tab:study-assumptions}, prepared days are
reoptimized while forecasts, thresholds, physical constraints, and prices
remain fixed. Model differences are Chronos-2 minus XGBoost; policy
differences are selected days minus daily planning. Adjacent evaluated
costs bracket sign changes without estimating exact crossings.

\subsection{Accounting and Study Boundaries}
\label{sec:accounting-boundaries}

All 182 operating days enter costs. Prepared-day counts include month starts;
update capture excludes month starts. Discharge days require power above
$10^{-4}$ kW, while all power values enter accounting. Counts of final
monthly peaks with positive net discharge use the same activity tolerance.
Overall value sums
monthly money amounts before normalization, rather than averaging percentages.

The evaluation data
were previously inspected, and the fixed Chronos-2 revision was obtained
after the evaluation period. The retrospective study evaluates the
forecasting procedures and operating policies through simulation.
Imbalance settlement is outside the accounting.

\section{Case Study Results}
\label{sec:case-study}

\subsection{Forecast Performance}
\label{sec:forecast-accuracy}

Table~\ref{tab:forecast-performance} compares update probabilities
on all eligible days and conditional timing on realized update days.
The scores are dimensionless; lower is better. Preparation decisions do
not select the scored dates.
\begin{table}[t]
\caption{Forecast performance on common evaluation dates}
\label{tab:forecast-performance}
\centering
\footnotesize
\sbox0{%
\begin{tabular}{lrr}
\toprule
Model & Update Brier & Timing Brier \\
\midrule
Chronos-2 & 0.0738 & 0.646 \\
XGBoost & 0.0805 & 0.729 \\
Seasonal Naive & 0.105 & 0.679 \\
\bottomrule
\end{tabular}%
}%
\ifdim\wd0>\columnwidth
\resizebox{\columnwidth}{!}{\usebox0}%
\else
\usebox0%
\fi
\end{table}

Chronos-2 reduced update Brier loss by 8.28\% relative to XGBoost and reduced timing Brier loss by 11.4\% relative to XGBoost (Table~\ref{tab:forecast-performance}). Chronos-2's monthly update Brier score was lower than XGBoost's in 3 of the 6 months; the timing Brier score was lower in 2 of the 6 months. Weighting each monthly score by the number of eligible days reproduces the pooled scores.

The lower pooled scores describe the average over the common evaluation
calendar. The monthly rankings show why average forecast performance
must be followed through the operating rule: the error on the dates that
ultimately set the monthly peaks can matter more economically than an
improvement spread across other dates.

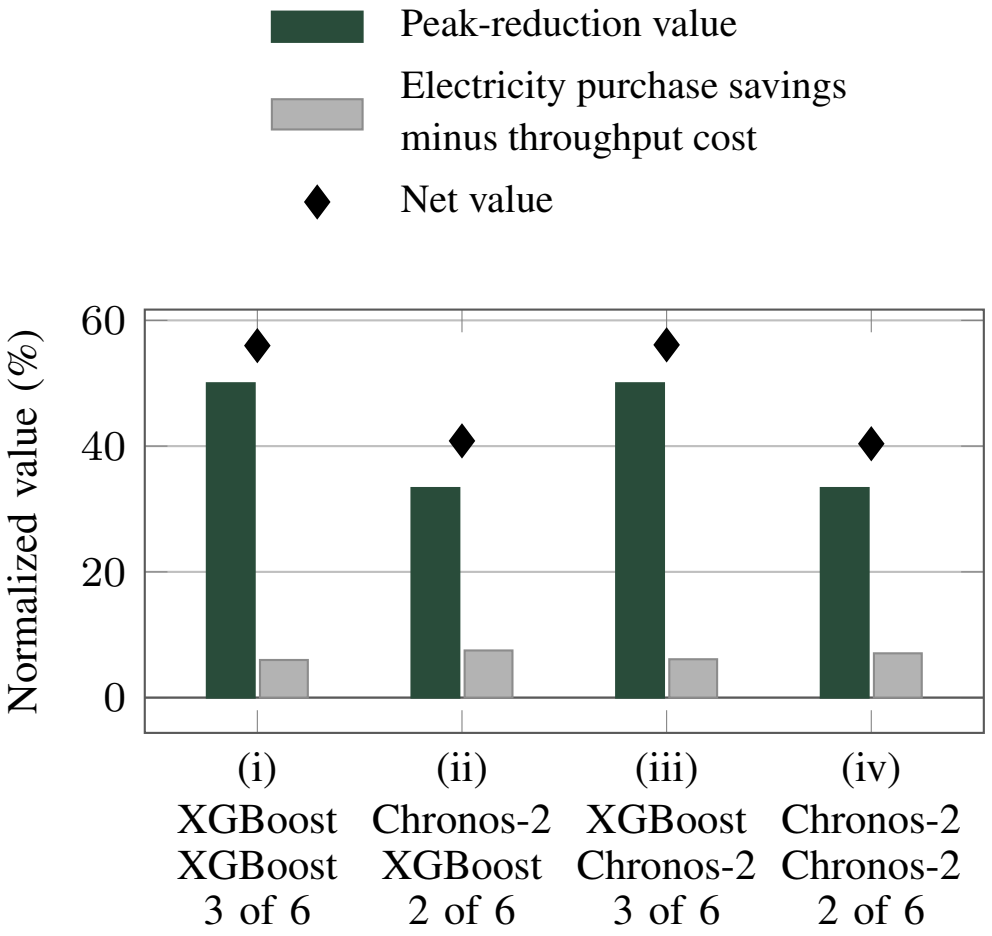
\begin{figure}[t]
\centering
\begin{tikzpicture}[font=\fontsize{8}{9.5}\selectfont]
\begin{axis}[at={(1.1cm,0cm)},anchor=south west,width=5.55cm,height=2.8cm,xmin=-.55,xmax=3.55,ymin=-5.61031410559,ymax=61.7134551615,xtick={0,1,2,3},xticklabels={{\shortstack{(i)\\XGBoost\\XGBoost\\3 of 6}},{\shortstack{(ii)\\Chronos-2\\XGBoost\\2 of 6}},{\shortstack{(iii)\\XGBoost\\Chronos-2\\3 of 6}},{\shortstack{(iv)\\Chronos-2\\Chronos-2\\2 of 6}}},ylabel={Normalized value (\%)},legend style={font=\fontsize{7.5}{9}\selectfont,at={(.5,1.16)},anchor=south,legend columns=1,draw=none,column sep=5pt,row sep=1pt},legend cell align=left,ymajorgrids=true,scale only axis,axis line style={black!65},tick label style={font=\fontsize{8}{9.5}\selectfont},label style={font=\fontsize{8}{9.5}\selectfont},title style={font=\fontsize{8}{9.5}\selectfont},scaled ticks=false,clip=false]
\draw[black!65] (axis cs:-.55,0)--(axis cs:3.55,0);
\addplot[ybar,area legend,bar width=9pt,bar shift=-5pt,green!45!black,fill=green!45!black] coordinates {(0,50) (1,33.3333333333) (2,50) (3,33.3333333333)};\addlegendentry{Peak-reduction value}
\addplot[ybar,area legend,bar width=9pt,bar shift=5pt,black!45,fill=black!30] coordinates {(0,5.98377834109) (1,7.49906480594) (2,6.10314105591) (3,7.04567243578)};\addlegendentry{\shortstack[l]{Electricity purchase savings\\minus throughput cost}}
\addplot[only marks,black,mark=diamond*,mark size=3pt] coordinates {(0,55.9837783411) (1,40.8323981393) (2,56.1031410559) (3,40.3790057691)};\addlegendentry{Net value}
\end{axis}
\end{tikzpicture}
\caption{Economic accounting over six months. The 100\% reference is peak-reduction value from rated discharge at all six final peaks. Dark bars show peak-reduction value; gray bars show electricity purchase savings minus throughput cost; black diamonds show net value. Labels (i)--(iv) identify probability then peak-hour models and counts of final peaks reduced by positive net discharge.}
\label{fig:forecast-component-value}
\end{figure}
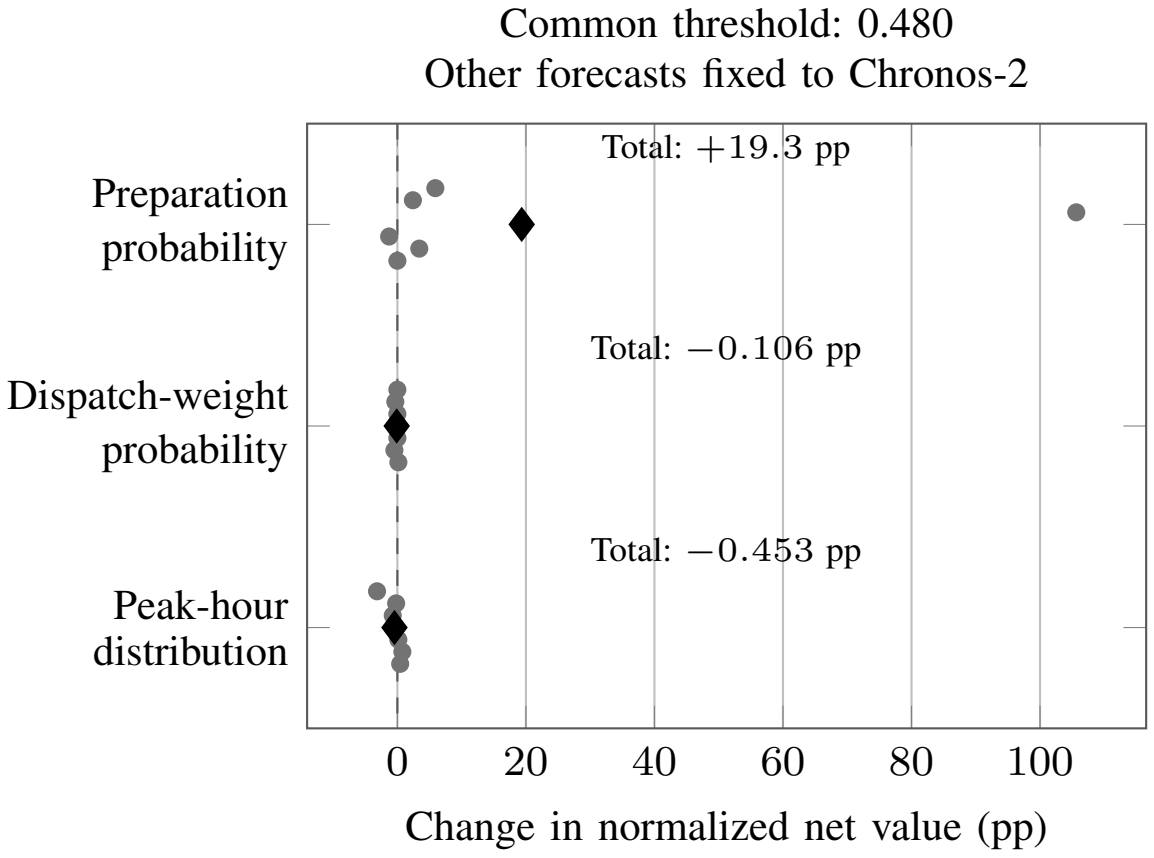
\begin{figure}[t]
\centering
\begin{tikzpicture}[font=\fontsize{8}{9.5}\selectfont]
\begin{axis}[at={(2.0cm,0cm)},anchor=south west,width=5.55cm,height=4.0cm,xmin=-14.0470299453,xmax=116.51331088,ymin=-.5,ymax=2.5,y dir=reverse,ytick={0,1,2},yticklabels={{\shortstack[r]{Preparation\\probability}},{\shortstack[r]{Dispatch-weight\\probability}},{\shortstack[r]{Peak-hour\\distribution}}},yticklabel style={align=right},xlabel={Change in normalized net value (pp)},xmajorgrids=true,scale only axis,axis line style={black!65},tick label style={font=\fontsize{8}{9.5}\selectfont},label style={font=\fontsize{8}{9.5}\selectfont},title style={font=\fontsize{8}{9.5}\selectfont},scaled ticks=false,clip=false]
\node[align=center,font=\fontsize{8}{9.5}\selectfont] at (axis description cs:.5,1.125) {Common threshold: 0.480\\Other forecasts fixed to Chronos-2};
\draw[black!65,dashed] (axis cs:0,-.5)--(axis cs:0,2.5);
\addplot[only marks,black!55,mark=*,mark size=1.5pt,forget plot] coordinates {(5.90351308612,-0.18) (2.41608844527,-0.12) (105.633282478,-0.06) (-1.2820080033,0.06) (3.40881009206,0.12) (0,0.18)};
\addplot[only marks,black,mark=diamond*,mark size=3pt,forget plot] coordinates {(19.3466143496,0)};
\node[anchor=center,font=\fontsize{6.5}{7.5}\selectfont,text width=4.4cm,align=center,inner sep=0pt] at (axis cs:51.2331404672,-0.37) {Total: $+19.3$ pp};
\addplot[only marks,black!55,mark=*,mark size=1.5pt,forget plot] coordinates {(-0.00408433075529,0.82) (-0.322788100921,0.88) (0,0.94) (0,1.06) (-0.465066484828,1.12) (0.153498304233,1.18)};
\addplot[only marks,black,mark=diamond*,mark size=3pt,forget plot] coordinates {(-0.106406768712,1)};
\node[anchor=center,font=\fontsize{6.5}{7.5}\selectfont,text width=4.4cm,align=center,inner sep=0pt] at (axis cs:51.2331404672,0.63) {Total: $-0.106$ pp};
\addplot[only marks,black!55,mark=*,mark size=1.5pt,forget plot] coordinates {(-3.16700154324,1.82) (-0.190980098705,1.88) (-0.722950051142,1.94) (0.152252678235,2.06) (0.774535660452,2.12) (0.433789133445,2.18)};
\addplot[only marks,black,mark=diamond*,mark size=3pt,forget plot] coordinates {(-0.453392370159,2)};
\node[anchor=center,font=\fontsize{6.5}{7.5}\selectfont,text width=4.4cm,align=center,inner sep=0pt] at (axis cs:51.2331404672,1.63) {Total: $-0.453$ pp};
\end{axis}
\end{tikzpicture}
\caption{Changes in normalized net value over the six study months. Circles show monthly changes and diamonds aggregate changes, in percentage points (pp), when one XGBoost input is replaced by Chronos-2. Differences are replacement minus original; positive differences favor the replacement.}
\label{fig:forecast-input-contrast}
\end{figure}

\begin{table*}[t]
\caption{Base-cost accounting over the six study months. Underlined values are best in each column; $(\uparrow)$: higher is better, $(\downarrow)$: lower is better.}
\label{tab:policy-accounting}
\centering
\fontsize{8}{9.5}\selectfont
\setlength{\tabcolsep}{3pt}
\begin{tabular}{@{}lllrrrrr@{}}
\toprule
\shortstack{Area\\forecast} & \shortstack{Retailer\\forecast} & Preparation & \shortstack{Peak-reduction\\value $(\uparrow)$\\{[thousand JPY]}} & \shortstack{Electricity\\purchase saving $(\uparrow)$\\{[thousand JPY]}} & \shortstack{Throughput\\cost $(\downarrow)$\\{[thousand JPY]}} & \shortstack{Net\\value $(\uparrow)$\\{[thousand JPY]}} & \shortstack{Normalized net\\value $(\uparrow)$\\{[\%]}} \\
\midrule
Chronos-2 & Chronos-2 & Selected days & 587 & 125 & \underline{0.958} & 711 & 40.4 \\
Chronos-2 & Chronos-2 & Every day & \underline{1760} & 989 & 6.77 & \underline{2740} & \underline{156} \\
XGBoost & Chronos-2 & Selected days & 880 & 106 & 1.09 & 985 & 56.0 \\
XGBoost & Chronos-2 & Every day & 1640 & \underline{1060} & 6.75 & 2690 & 153 \\
Seasonal Naive & Seasonal Naive & Selected days & 535 & 115 & 1.21 & 649 & 36.9 \\
Seasonal Naive & Seasonal Naive & Every day & 1120 & 885 & 7.30 & 2000 & 114 \\
\bottomrule
\end{tabular}
\end{table*}

\subsection{Forecast Information and Economic Value}
\label{sec:operational-outcomes}
\label{sec:component-value}

Fig.~\ref{fig:forecast-component-value} compares the four combinations
of probability and timing models under model-specific preparation
thresholds. In all four configurations, one probability model supplies
day selection and planning weights, with a shared \mbox{Chronos-2} retailer forecast.
The simulated outcomes use the common monetary reference in
\eqref{eq:normalized-value}. The 100\% reference sums the peak-reduction
value of rated battery discharge at the final regional peak of each of
the six study months.
Under model-specific thresholds, the black diamonds in Fig.~\ref{fig:forecast-component-value} show 56.0\% normalized net value for XGBoost probability and timing, configuration (i), and 40.4\% for Chronos-2 probability and timing, configuration (iv). Comparing configurations (iv) and (i), Chronos-2's net value was 15.6 percentage points lower than XGBoost's. For XGBoost probability with Chronos-2 timing, configuration (iii), the black diamond shows 56.1\% normalized net value. The complete-model comparison evaluates forecasts jointly with model-specific operating-day selection.

Dark bars show peak-reduction value; light bars show electricity purchase
savings minus throughput cost. The sum of the two contributions is net
value, shown by black diamonds. An upward light bar means that purchase
savings exceed throughput cost. The counts below the model labels show
final monthly peaks with positive net discharge.
With probability and timing supplied by the same area model, Chronos-2 (iv) selected 24 days for planning and XGBoost (i) selected 25 days. The selected days include the first calendar day of all 6 study months. The counts beneath the configuration labels in Fig.~\ref{fig:forecast-component-value} show positive net discharge at 2 of the 6 final monthly peaks for Chronos-2 (iv) and 3 of the 6 for XGBoost (i). Only Chronos-2 selected the final peak day in September 2025; only XGBoost selected the final peak day in December 2025 and January 2026. Threshold-based day selection determines which final peak days were available for planned discharge.

Selecting a day for planning does not itself guarantee net discharge at
the final peak. Capturing an intermediate update day and reducing the final
monthly peak are distinct achievements. Monthly value can remain positive
when the final peak is missed, because the battery changes purchases at
other times.

Fig.~\ref{fig:forecast-input-contrast} changes one forecast input
at a time under the common threshold of \StudyChronosThreshold{}.
Each comparison replaces one XGBoost input with the corresponding Chronos-2 input;
the remaining inputs and retailer forecast are fixed to Chronos-2.
At the common threshold of 0.480, replacing XGBoost with Chronos-2 changed normalized net value by +19.3 percentage points for preparation probability, -0.106 percentage points for planning-weight probability, and -0.453 percentage points for timing (Fig.~\ref{fig:forecast-input-contrast}). Each difference is the value after replacement minus the value before replacement. The input-replacement comparisons hold the other inputs and retailer forecast fixed to Chronos-2 and are not additive shares of the value difference between complete models under model-specific thresholds.

The positive preparation contrast holds the decision boundary and other
forecasts fixed. The complete-model comparison also changes timing,
planning weights, and selected thresholds. A positive difference in the
preparation-only comparison therefore does not establish the value ranking
of the complete configurations.

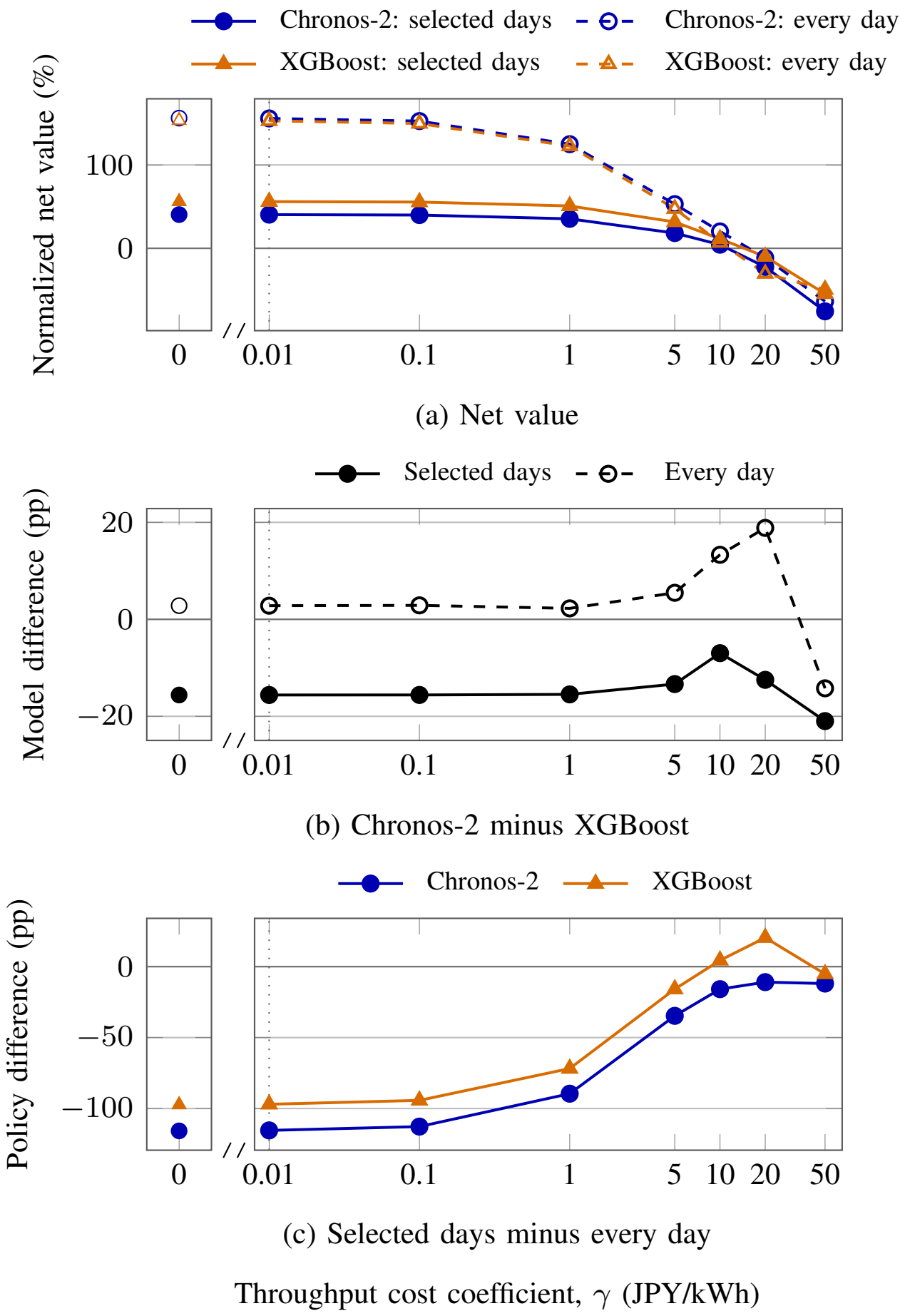
\begin{figure}[t]
\centering
\begin{tikzpicture}[font=\fontsize{8}{9.5}\selectfont]
\begin{axis}[at={(.95cm,7.750cm)},anchor=south west,width=.6cm,xmin=-.5,xmax=.5,xtick={0},xticklabels={0},ylabel={Normalized net value (\%)},ymin=-98.8168627501,ymax=179.384090434,height=2.15cm,ymajorgrids=true,scale only axis,axis line style={black!65},tick label style={font=\fontsize{8}{9.5}\selectfont},label style={font=\fontsize{8}{9.5}\selectfont},title style={font=\fontsize{8}{9.5}\selectfont},scaled ticks=false,clip=false]
\addplot[black!55,thin,forget plot] coordinates {(-0.5,0) (0.5,0)};
\addplot[only marks,mark size=2pt,blue!70!black,mark=*,forget plot] coordinates {(0,40.4337173337)};
\addplot[only marks,mark size=2pt,blue!70!black,dashed,mark=o,mark options={solid},forget plot] coordinates {(0,156.200677668)};
\addplot[only marks,mark size=2pt,orange!85!black,mark=triangle*,forget plot] coordinates {(0,56.0457576403)};
\addplot[only marks,mark size=2pt,orange!85!black,dashed,mark=triangle,mark options={solid},forget plot] coordinates {(0,153.385982615)};
\end{axis}
\begin{axis}[at={(1.95cm,7.750cm)},anchor=south west,width=5.45cm,xmode=log,xmin=.008,xmax=65,xtick={.01,.1,1,5,10,20,50},xticklabels={0.01,0.1,1,5,10,20,50},yticklabels={},legend style={font=\fontsize{7}{8.5}\selectfont,draw=none,legend columns=2,at={(.5,1.03)},anchor=south,column sep=4pt,row sep=1pt},legend cell align=left,ymin=-98.8168627501,ymax=179.384090434,height=2.15cm,ymajorgrids=true,scale only axis,axis line style={black!65},tick label style={font=\fontsize{8}{9.5}\selectfont},label style={font=\fontsize{8}{9.5}\selectfont},title style={font=\fontsize{8}{9.5}\selectfont},scaled ticks=false,clip=false]
\addplot[black!55,thin,forget plot] coordinates {(0.008,0) (65,0)};
\draw[black!60,dotted] (axis cs:.01,-98.8168627501)--(axis cs:.01,179.384090434);
\addplot[line width=.75pt,mark size=2pt,blue!70!black,mark=*] coordinates {(0.01,40.3790057691) (0.1,39.8905837793) (1,35.3526877879) (5,18.2781652798) (10,4.34486341899) (20,-22.4054683027) (50,-75.6334499848)};\addlegendentry{Chronos-2: selected days}
\addplot[line width=.75pt,mark size=2pt,blue!70!black,dashed,mark=o,mark options={solid}] coordinates {(0.01,155.814701883) (0.1,152.640130857) (1,124.923606678) (5,52.9754341194) (10,20.2235368287) (20,-11.4636521506) (50,-63.6861882083)};\addlegendentry{Chronos-2: every day}
\addplot[line width=.75pt,mark size=2pt,orange!85!black,mark=triangle*] coordinates {(0.01,55.9837783411) (0.1,55.4870688279) (1,50.832713442) (5,31.6321259817) (10,11.3239106209) (20,-9.92385293524) (50,-54.6419553374)};\addlegendentry{XGBoost: selected days}
\addplot[line width=.75pt,mark size=2pt,orange!85!black,dashed,mark=triangle,mark options={solid}] coordinates {(0.01,153.001669219) (0.1,149.759377494) (1,122.664137739) (5,47.5012834101) (10,6.9138400035) (20,-30.3224761327) (50,-49.4575793743)};\addlegendentry{XGBoost: every day}
\end{axis}
\node[font=\footnotesize] at (4.2,6.950) {(a) Net value};
\draw[black] (1.66,7.680)--(1.73,7.820) (1.79,7.680)--(1.86,7.820);
\begin{axis}[at={(.95cm,3.950cm)},anchor=south west,width=.6cm,xmin=-.5,xmax=.5,xtick={0},xticklabels={0},ylabel={Model difference (pp)},ymin=-24.9765265103,ymax=22.843855845,height=2.15cm,ymajorgrids=true,scale only axis,axis line style={black!65},tick label style={font=\fontsize{8}{9.5}\selectfont},label style={font=\fontsize{8}{9.5}\selectfont},title style={font=\fontsize{8}{9.5}\selectfont},scaled ticks=false,clip=false]
\addplot[black!55,thin,forget plot] coordinates {(-0.5,0) (0.5,0)};
\addplot[only marks,mark size=2pt,black,mark=*,forget plot] coordinates {(0,-15.6120403066)};
\addplot[only marks,mark size=2pt,black,dashed,mark=o,mark options={solid},forget plot] coordinates {(0,2.81469505317)};
\end{axis}
\begin{axis}[at={(1.95cm,3.950cm)},anchor=south west,width=5.45cm,xmode=log,xmin=.008,xmax=65,xtick={.01,.1,1,5,10,20,50},xticklabels={0.01,0.1,1,5,10,20,50},yticklabels={},legend style={font=\fontsize{7}{8.5}\selectfont,draw=none,legend columns=2,at={(.5,1.03)},anchor=south,column sep=4pt,row sep=1pt},legend cell align=left,ymin=-24.9765265103,ymax=22.843855845,height=2.15cm,ymajorgrids=true,scale only axis,axis line style={black!65},tick label style={font=\fontsize{8}{9.5}\selectfont},label style={font=\fontsize{8}{9.5}\selectfont},title style={font=\fontsize{8}{9.5}\selectfont},scaled ticks=false,clip=false]
\addplot[black!55,thin,forget plot] coordinates {(0.008,0) (65,0)};
\draw[black!60,dotted] (axis cs:.01,-24.9765265103)--(axis cs:.01,22.843855845);
\addplot[line width=.75pt,mark size=2pt,black,mark=*] coordinates {(0.01,-15.604772572) (0.1,-15.5964850486) (1,-15.4800256541) (5,-13.3539607019) (10,-6.97904720191) (20,-12.4816153675) (50,-20.9914946474)};\addlegendentry{Selected days}
\addplot[line width=.75pt,mark size=2pt,black,dashed,mark=o,mark options={solid}] coordinates {(0.01,2.8130326639) (0.1,2.88075336269) (1,2.25946893892) (5,5.47415070933) (10,13.3096968252) (20,18.858823982) (50,-14.2286088341)};\addlegendentry{Every day}
\end{axis}
\node[font=\footnotesize] at (4.2,3.150) {(b) Chronos-2 minus XGBoost};
\draw[black] (1.66,3.880)--(1.73,4.020) (1.79,3.880)--(1.86,4.020);
\begin{axis}[at={(.95cm,0.150cm)},anchor=south west,width=.6cm,xmin=-.5,xmax=.5,xtick={0},xticklabels={0},ylabel={Policy difference (pp)},ymin=-129.383518688,ymax=34.0151815506,height=2.15cm,ymajorgrids=true,scale only axis,axis line style={black!65},tick label style={font=\fontsize{8}{9.5}\selectfont},label style={font=\fontsize{8}{9.5}\selectfont},title style={font=\fontsize{8}{9.5}\selectfont},scaled ticks=false,clip=false]
\addplot[black!55,thin,forget plot] coordinates {(-0.5,0) (0.5,0)};
\addplot[only marks,mark size=2pt,blue!70!black,mark=*,forget plot] coordinates {(0,-115.766960335)};
\addplot[only marks,mark size=2pt,orange!85!black,mark=triangle*,forget plot] coordinates {(0,-97.3402249748)};
\end{axis}
\begin{axis}[at={(1.95cm,0.150cm)},anchor=south west,width=5.45cm,xmode=log,xmin=.008,xmax=65,xtick={.01,.1,1,5,10,20,50},xticklabels={0.01,0.1,1,5,10,20,50},yticklabels={},legend style={font=\fontsize{7}{8.5}\selectfont,draw=none,legend columns=2,at={(.5,1.03)},anchor=south,column sep=4pt,row sep=1pt},legend cell align=left,ymin=-129.383518688,ymax=34.0151815506,height=2.15cm,ymajorgrids=true,scale only axis,axis line style={black!65},tick label style={font=\fontsize{8}{9.5}\selectfont},label style={font=\fontsize{8}{9.5}\selectfont},title style={font=\fontsize{8}{9.5}\selectfont},scaled ticks=false,clip=false]
\addplot[black!55,thin,forget plot] coordinates {(0.008,0) (65,0)};
\draw[black!60,dotted] (axis cs:.01,-129.383518688)--(axis cs:.01,34.0151815506);
\addplot[line width=.75pt,mark size=2pt,blue!70!black,mark=*] coordinates {(0.01,-115.435696114) (0.1,-112.749547077) (1,-89.5709188904) (5,-34.6972688396) (10,-15.8786734097) (20,-10.9418161521) (50,-11.9472617765)};\addlegendentry{Chronos-2}
\addplot[line width=.75pt,mark size=2pt,orange!85!black,mark=triangle*] coordinates {(0.01,-97.017890878) (0.1,-94.272308666) (1,-71.8314242974) (5,-15.8691574283) (10,4.4100706174) (20,20.3986231974) (50,-5.18437596315)};\addlegendentry{XGBoost}
\end{axis}
\node[font=\footnotesize] at (4.2,-0.650) {(c) Selected days minus every day};
\draw[black] (1.66,0.080)--(1.73,0.220) (1.79,0.080)--(1.86,0.220);
\node at (4.2,-1.2) {Throughput cost coefficient, $\gamma$ (JPY/kWh)};
\end{tikzpicture}
\caption{Cost and preparation-policy comparison over the six study months. Panel (a) shows normalized net value in percent. Panels (b) and (c) show differences in percentage points (pp): (b) is Chronos-2 minus XGBoost, and (c) is selected-days minus every-day planning. Solid lines with filled markers denote selected days; dashed lines with open markers denote every-day planning. Positive differences favor Chronos-2 in (b) and selected days in (c). The isolated zero-cost column shares each panel's vertical scale, positive costs use a logarithmic axis, and the dotted line marks the base cost.}
\label{fig:cost-policy-value}
\end{figure}

\subsection{Operating-Rule and Throughput-Cost Dependence}
\label{sec:daily-preparation}

Daily planning retains the forecast probability and timing weights
but optimizes every day. Table~\ref{tab:policy-accounting} compares
daily planning with threshold-based preparation at the base cost for each model.
Monetary entries are in thousand JPY. Purchase saving is the negative
of the incremental electricity purchase cost.
Table~\ref{tab:policy-accounting} separates peak-reduction value, electricity purchase saving, and throughput cost at the base condition. With every-day planning, peak-reduction value was 1760 thousand JPY for Chronos-2 and 1640 thousand JPY for XGBoost. Chronos-2's electricity purchase saving was 68.0 thousand JPY lower than XGBoost's. After throughput costs, the Chronos-2 minus XGBoost net-value difference was +49.5 thousand JPY, or +2.81 percentage points.

Using Seasonal Naive for area and retailer demand yielded normalized net values of 36.9\% with selected days and 114\% with every-day planning. The Seasonal Naive baseline changes the retailer-demand forecast as well as the area-derived probabilities and timing used for planning.

Within the comparison between Chronos-2 and XGBoost, higher net value for Chronos-2
under daily planning comes from greater
peak-reduction value, while XGBoost achieves larger electricity purchase
savings. The net outcome combines both contributions and throughput cost.
Daily planning expands the days available for peak reduction and purchase
savings; Chronos-2 and XGBoost produce different daily schedules.

For Chronos-2 and XGBoost, Fig.~\ref{fig:cost-policy-value} varies throughput cost while keeping
forecasts, thresholds, prices, and physical battery settings fixed. Every
prepared day is reoptimized at each coefficient.
At the basic cost, every-day planning yielded 156\% normalized net value for Chronos-2 and 153\% for XGBoost; Chronos-2's normalized net value was 2.81 percentage points higher than XGBoost's (Fig.~\ref{fig:cost-policy-value}). Net value for Chronos-2 and XGBoost under selected-day and every-day planning changed sign between evaluated throughput costs $\gamma=10.0$ and $20.0$ JPY/kWh. Every-day Chronos-2 minus XGBoost value changed sign between evaluated throughput costs $\gamma=20.0$ and $50.0$ JPY/kWh. XGBoost selected-day minus every-day value changed sign twice: between evaluated throughput costs $\gamma=5.00$ and $10.0$ JPY/kWh; and between evaluated throughput costs $\gamma=20.0$ and $50.0$ JPY/kWh. The reported cost intervals are brackets between evaluated points, not estimated crossing locations.

The cost comparison distinguishes a policy's relative advantage from positive net
value. Changes in the preferred policy and model occur over different
intervals of the tested cost grid, so increasing cost does not yield one
universal ordering of day selection and daily planning.

\section{Discussion}

\subsection{Forecast Scores and Operating Decisions}
\label{sec:activation-costs}

Forecast scores average errors across eligible dates, whereas economic
value reflects particular operating decisions. Peak-reduction value depends
on one final peak hour per month. A smaller average error can therefore
coexist with a missed opportunity at a financially important hour.
Moreover, the threshold minimizes validation classification errors, whereas
monetary value depends on peak reduction, electricity purchases, and
throughput. The controlled substitutions show the largest value difference
when the preparation probability changes: admitting or excluding a day
changes the opportunity for both peak response and price-dependent operation.
The smaller, negative timing and planning-weight contrasts apply to the
experiment with a common threshold and remaining inputs fixed at Chronos-2.

The final-peak counts and economic accounting in
Fig.~\ref{fig:forecast-component-value} connect the monetary totals
to operation at financially important hours. The counts and accounting
show why average forecast error and realized economic value evaluate different outcomes.
The complete-configuration comparison changes forecast inputs together
with model-specific thresholds. The one-input comparisons instead hold
the threshold and all remaining forecasts fixed. The complete-model and
one-input comparisons address different questions. The one-input differences
do not form an additive decomposition of the complete-configuration difference.

\subsection{Costs and Choice of Operating Days}

Daily planning makes electricity purchase savings available on days
with low peak-update probability. Daily planning still uses demand forecasts
to choose charging and discharging. Reoptimization allows the schedules to respond
to throughput cost. Comparing the resulting net values identifies ranking
changes and evaluated cost points at which all four cost-sweep policies
have negative value.
An operator should assess day selection and scheduling costs together with
the forecasting model.

The base-cost accounting further separates two mechanisms. The daily
Chronos-2 plan realizes more peak-reduction value, whereas the daily
XGBoost plan saves more on electricity purchases. Explaining the
daily-planning advantage only by purchase savings would omit peak-reduction
value; explaining the advantage only by peak capture would omit purchase
savings. Economic evaluation needs both peak reduction and purchase savings,
and the relative importance of the two mechanisms can change when
throughput becomes more expensive.

\subsection{Limits of Retrospective Evidence}

The evidence covers one area, one retailer, and six evaluated months from
previously inspected data. Chronos-2 was introduced during the evaluation
period~\cite{ansari2025chronos2}; the case study applies a later fixed
revision~\cite{amazon_chronos2_revision} to historical
observations. The simulation assumes timely demand and price availability and execution
of the fixed battery commands. Electricity accounting excludes imbalance
and other settlement charges. Historical residuals also assume that past
forecast errors remain informative. Additional years, areas, and prospective
trials with timestamped inputs and execution records would establish how
often the observed model and policy rankings recur under actual operating conditions.

\section{Conclusion}

In the six evaluated months, Chronos-2 without fine-tuning achieved lower average errors for
peak-update probabilities and conditional peak hours than XGBoost.
Local residuals and validation data connected Chronos-2 and XGBoost
to operating decisions.

Under model-specific day-selection thresholds, XGBoost achieved higher
net value than Chronos-2 despite larger forecast errors. At a common threshold,
the one-input comparisons
associated the largest value difference with the probability used to choose
operating days, rather than the inputs allocating discharge within operating days.

At the base cost, daily planning gave Chronos-2 higher net value than
XGBoost. The accounting comparison distinguished peak-reduction value from
electricity purchase savings. Reoptimized schedules showed further
dependence on throughput cost. Forecast
models should therefore be assessed jointly with operating rules and
cost conditions.

\section*{Data and Code Availability}

Code and manuscript-generation sources are recorded in the study
repository \cite{area_peak_current_code}. Verified aggregates and run
provenance are retained in private archives. Retailer demand records remain
access restricted.

\section*{Acknowledgment}
The authors used OpenAI Codex \cite{openai_codex} to assist with drafting
and revising the English text in the abstract and the Introduction,
Problem Formulation, Method, Case-Study Setup and Results, Discussion,
and Conclusion sections. Codex also assisted with manuscript-generation
code and figure layout. The authors reviewed and edited the AI-assisted
content and take full responsibility for the final manuscript.

\bibliographystyle{IEEEtran}
\bibliography{bib/references}

\end{document}